\AddToHook{package/hyperref/after}{\let\RASTIlinkedcaption\caption}
\documentclass[fleqn,usenatbib,onecolumn]{rasti}
\usepackage{newtxtext,newtxmath}
\usepackage[T1]{fontenc}
\DeclareRobustCommand{\VAN}[3]{#2}
\let\VANthebibliography\thebibliography
\def\thebibliography{\DeclareRobustCommand{\VAN}[3]{##3}\VANthebibliography}
\let\caption\RASTIlinkedcaption
\hypersetup{pdftitle={A Transformer for Wide-Field Star Identification and Astrometric Initialization},
  pdfauthor={Zhenye Li, Cunshi Wang, Tongyu Liu, Jifeng Liu, Song Wang}}
\makeatletter
\def\fps@figure{htbp}
\def\fps@table{htbp}
\makeatother
\usepackage{graphicx}
\usepackage{amsmath}
\usepackage{booktabs}
\DeclareUnicodeCharacter{2500}{\textemdash}

\title[Wide-Field Star Identification]{A Transformer for Wide-Field Star Identification and Astrometric Initialization}
\author[Z. Li et al.]{
Zhenye Li,$^{1,2}$
Cunshi Wang,$^{1,2}$
Tongyu Liu,$^{2}$
Jifeng Liu$^{1,3}$\thanks{Corresponding author. E-mail: jfliu@nao.cas.cn}
and Song Wang$^{2,4}$\thanks{Corresponding author. E-mail: songw@bao.ac.cn}\\
$^{1}$School of Astronomy and Space Science, University of Chinese Academy of Sciences, Beijing 100049, China\\
$^{2}$National Astronomical Observatories, Chinese Academy of Sciences, Beijing 100101, China\\
$^{3}$New Cornerstone Science Laboratory, National Astronomical Observatories, Chinese Academy of Sciences, Beijing, 100101, China\\
$^{4}$Institute for Frontiers in Astronomy and Astrophysics, Beijing Normal University, Beijing, 102206, China
}
\date{}
\pubyear{\the\year{}}

\begin{document}
\label{firstpage}
\pagerange{\pageref{firstpage}--\pageref{lastpage}}
\maketitle

\begin{abstract}
Astrometric Initialization requires reliable associations between detected stars and catalog sources, which is challenging for wide-angle images with unknown camera characteristics and pointing. 
In this work, we develop a fast learned front-end for World Coordinate System (WCS) initialization that directly predicts catalog identifiers from detected star coordinates across broad field-of-view (FOV) and distortion ranges.
Two models are trained covering $30\degr$--$100\degr$ and $10\degr$--$35\degr$ respectively, and are evaluated using controlled simulations, real astronomical images, and a downstream WCS pipeline benchmarked against Astrometry.net.
For successful solutions on meteor-monitoring and TESS data, our WCS pipeline reduces median runtime by about 70\% and 52\%, and median pixel residuals by 39\% and 28\%, respectively, compared with Astrometry.net with the same configuration.
On simulated samples covering over 1,700 lens configurations, the two models achieve per-position classification accuracies of 95\% and 96\%, showing their generalizability across a range of common photographic lenses.
Ablation tests show that brightness ordering affects star identification most strongly,
whereas other components have smaller effects.
Our method provides a fast, effective way to initialize the WCS for wide-field astronomical imaging.
\end{abstract}

\begin{keywords}
Machine Learning -- Astrometry -- Astronomy image processing -- Astronomy software -- Calibration -- Wide-field telescopes
\end{keywords}

\section{Introduction}

Astrometry provides positional and motional information of celestial sources. As an important component of astronomy, World Coordinate System (WCS) describes the mapping between image pixels and celestial coordinates. Plate-solving establishes this mapping by matching detected stars to a reference catalog and determining the image pointing, scale, and orientation. However, when reliable initial pointing information is unavailable, blind plate-solving is required.

Blind plate-solving has a wide range of applications, especially for calibrating images without an initial pointing estimate, which is one motivation of Astrometry.net \citep{Lang_2010}. A related requirement arises in attitude determination for mobile platforms, including satellite star trackers and imaging systems used to support celestial navigation on aircraft and ships. Identifying a star field without an initial attitude estimate is known as the lost-in-space problem, and the resulting star correspondences provide the basis for determining the camera attitude \citep{a2010093,s20092579}. For moving platforms, faster star identification can shorten the interval between image acquisition and a pointing estimate.

Traditional blind plate-solving methods commonly use geometric hashing of stellar asterisms. Astrometry.net \citep{Lang_2010} matches patterns of three to five stars against precomputed indices and applies rigorous probabilistic verification to recover WCS solutions for diverse astronomical images. The Astrometric STAcking Program\footnote{\url{https://www.hnsky.org/astap_astrometric_solving.htm}} (ASTAP) uses a related approach based on four-star patterns.
In addition, star tracker research has also developed a rich family of lost-in-space identification methods, including Pyramid, voting-based methods, non-dimensional variants, and recursive approaches \citep{a2010093,s20092579,Mortari2004Pyramid,s20092697,brown2017tetra}.

Recently, machine learning has been introduced into star identification through convolutional networks, Transformers, and graph neural networks \citep{2019IEEEA...792193X,s20133684,s21227686,rs13224541,zhang2024sifter,2025wacv.conf..878H}. However, most are designed for spacecraft star trackers and generally do not produce an identifier for every input star. SIGNN is the only exception and targets a narrower field of view (FOV) of 10 degrees.
In this study, we propose two Transformer-based models for WCS calibration:
a wide-field model covering FOVs of $30\degr$--$100\degr$ and a medium-field model covering FOVs of $10\degr$--$35\degr$. We evaluate downstream WCS performance on meteor-monitoring \citep{10.1117/1.JATIS.10.4.044003,Li_2024} and TESS images \citep{10.1117/12.2233418}, supported by complementary simulation and star identification tests.

\section{Data Preparation}

The model input is a sequence of star coordinates detected in a single image using tools such as SExtractor \citep{SExtractor} or DAOStarFinder \citep{Stetson_1987}. Each detected star is predicted by the model as either a catalog source or a false star.
Inputs Shorter than the model desired are padded, and training and evaluation use all non-padding positions. Predicted source identifiers can be mapped to catalog coordinates for WCS fitting or camera parameter calibration. We use two models that cover partly overlapping FOV ranges of $30\degr$--$100\degr$ and $10\degr$--$35\degr$.

Gaia DR3 is the primary all-sky catalog used for the relatively bright stars considered in this study \citep{gaiadr3}, but it is incomplete at the very bright end. We therefore supplement it with 1,583 sources from the Hipparcos Catalog \citep{1997A&A...323L..49P}. The model predicts an ID in this hybrid catalog, which is mapped to the corresponding Gaia DR3 or Hipparcos source identifier.
The $30\degr$--$100\degr$ model uses a magnitude limit of 7 and contains 7,376 stars. The $10\degr$--$35\degr$ model uses a magnitude limit of 8.3 and contains 48,401 stars. These catalog IDs can be used to obtain J2000 RA/Dec coordinates.
Stellar proper motion is not included, since its effect on the WCS fitting accuracy is negligible (see Section~\ref{sec:proper-motion} for the test).

Each star is represented by four normalized Cartesian and polar coordinate features, $(x, y, r, \theta)$. The normalized image coordinates are computed relative to the image center and divided by the image width. The polar features serve as auxiliary geometric inputs, providing radial and directional cues relevant to wide-field distortion. The $30\degr$--$100\degr$ model uses 20--30 stars per sample and a maximum sequence length of 30. The $10\degr$--$35\degr$ model uses 25--40 stars per sample and a maximum sequence length of 40.

Training samples are generated entirely by simulation. The goal is not to reproduce a specific camera, but to cover a family of pointings and distortion models. The M3 system uses a camera model that combines a radial distortion polynomial, focal length, principal point, and a rotation matrix to map measured pixel coordinates to celestial directions \citep{10.1117/1.JATIS.10.4.044003,Li_2024}. In this model, the measured pixel coordinate is first converted into a virtual undistorted coordinate by
\begin{equation}
\left(
\begin{array}{c}
x'_i \\
y'_i
\end{array}
\right)
=
\left(
\begin{array}{c}
x_i-x_0 \\
y_i-y_0
\end{array}
\right)
\left(1+k_1 r^2+k_2 r^4+\cdots\right),
\end{equation}
where $r=\sqrt{{(x_i-x_0)}^2+{(y_i-y_0)}^2}$.
The camera coordinate is then mapped to a celestial direction using
\begin{equation}
\left(
\begin{array}{c}
x_{ci} \\
y_{ci} \\
z_{ci}
\end{array}
\right)
=
R
\left(
\begin{array}{c}
x'_i \\
y'_i \\
f
\end{array}
\right).
\end{equation}
Here $(x_i,y_i)$ is the measured pixel coordinate, $(x_0,y_0)$ is the principal point, $(x'_i,y'_i)$ is the virtual undistorted coordinate, $f$ is the focal length, $R$ is the rotation matrix, and $(x_{ci},y_{ci},z_{ci})$ gives the corresponding celestial direction. The radial distortion polynomial uses two coefficients, $k_1$ and $k_2$, in the present simulation. This inverse pixel-to-sky mapping differs from the common computer-vision convention that maps ideal pinhole coordinates to distorted image coordinates. This low-dimensional radial model may be regarded as a simplification of the Brown-Conrady calibration tradition \citep{brown1971close,Brown1966DecenteringDO}. It is also related to the SIP polynomial distortion family, but has far fewer free distortion parameters \citep{2005ASPC..347..491S}. The restricted model sacrifices general non-radial distortions, but it reduces the number of parameters and is suitable for fast online calibration from a small number of bright reference stars.

For each random sky pointing and camera configuration, catalog stars within the FOV are rotated into camera coordinates, projected into the image plane with radial distortion, and normalized. The simulated camera randomizes FOV, principal point, width-to-height ratio, radial distortion, and mirror orientation. A horizontal mirror operation is applied with 50\% probability. Input stars are sorted from bright to faint.
We randomly draw a standard deviation $\sigma$ from 0--0.3 mag, then add Gaussian noise with this standard deviation to each stellar magnitude to perturb the ordering.

Coordinate noise is Gaussian with a standard deviation of approximately $1/5000$ of the horizontal FOV, equivalent to about 0.4 pixel for a 1,920-pixel-wide image. Tests of the M3 system with 6.5 and 8.0 mm lenses found stellar astrometric fitting residuals at the 0.1-pixel level \citep{Li_2024}, thus we increase this empirical scale by a factor of four.

Stars can be removed through two independent processes: uniform random dropout and magnitude-dependent dropout. For a star of magnitude $m$, the combined dropout probability is
\begin{equation}
\mbox{$\displaystyle p_{\rm drop}=1-(1-p_{\rm uniform})\left[1-k(m+1.48)\right]$}.
\end{equation}
where $p_{\rm uniform}\sim\mathcal{U}(0,p_{\rm uniform,max})$ and $k\sim\mathcal{U}(0,k_{\max})$ are independently drawn for each simulated sample.  Here, $\mathcal{U}(a,b)$ denotes the continuous uniform distribution on the interval $[a,b]$. Sirius is the brightest star in the Hipparcos catalog used here, with $V=-1.44$. The offset 1.48 is slightly greater than $|V_{\rm Sirius}|=1.44$, ensuring that $m+1.48$ is positive for every catalog star. Consequently, this component of the dropout probability is nearly zero for Sirius and increases linearly with magnitude toward fainter stars.

False stars are inserted at random normalized image positions and assigned a false star class label of 0. The wide-field model uses higher maximum false-star and dropped-star rates than the $10\degr$--$35\degr$ model to reflect the more difficult detection conditions in meteor camera images.

Table~\ref{tab:parameter-summary} summarizes the main data generation, model, and training parameters used for the two models. Both models use about 10 million simulated training samples and 500,000 simulated validation samples.
Although the models contain far more trainable parameters than output classes (39.06 million versus 7,377 and 133.96 million versus 48,402), these parameters encode star-field geometry in a distributed representation, rather than storing individual stars or star pairs explicitly.
Implemented with vectorized matrix operations, the model remains computationally efficient.

\begin{table}
\caption{Data generation, model, and training parameters for the two models.}
\label{tab:parameter-summary}
\centering
\begingroup
\fontsize{9}{11}\selectfont
\setlength{\tabcolsep}{1.5pt}
\renewcommand{\arraystretch}{1.15}
\begin{tabular*}{0.84\linewidth}{@{\extracolsep{\fill}}lcc@{}}
\hline\hline
Parameter & $30\degr$--$100\degr$ model & $10\degr$--$35\degr$ model \\
\hline
\multicolumn{3}{c}{Data generation parameters} \\
\hline
Training FOV & $30\degr$--$100\degr$ & $10\degr$--$35\degr$  \\
Principal point perturbation & \multicolumn{2}{c}{$\pm$10\% around image center} \\
Radial distortion coefficient $k_1$ & $[-0.1, 0.3]$ & $[-0.1, 0.3]$ \\
Radial distortion coefficient $k_2$ & $[-0.1, 0.3]$ & $[-0.1, 0.3]$ \\
Width-to-height ratio & $[0.5, 2]$ & $[0.5, 2]$ \\
Horizontal mirroring & 50\% probability & 50\% probability \\
Coordinate Gaussian noise & \multicolumn{2}{c}{Horizontal FOV$/5000$} \\
Max uniform drop rate & 0.30 & 0.20 \\
Max magnitude-drop coefficient & 0.05 & 0.02 \\
Max false star ratio & 0.30 & 0.20 \\
Magnitude ordering noise & 0.30 mag & 0.30 mag \\
\hline
\multicolumn{3}{c}{Model parameters} \\
\hline
Target FOV & $30\degr$--$100\degr$ & $10\degr$--$35\degr$  \\
Input stars & 20--30 & 25--40 \\
Maximum sequence length & 30 & 40 \\
Magnitude limit & 7 & 8.3 \\
Output classes & 7,377 & 48,402 \\
Model dimension & 800 & 1,280 \\
Attention heads & 8 & 8 \\
Attention-head dimension ($d/8$) & 100 & 160 \\
Transformer encoder layers & 8 & 10 \\
Feed-forward hidden dimension & 1,200 & 1,920 \\
Feed-forward/bottleneck activation & GELU & GELU \\
Encoder normalization scheme & Post-LayerNorm & Post-LayerNorm \\
Dropout rate & 0.1 & 0.1 \\
Output bottleneck dimension & 384 & 384 \\
Trainable parameters & 39.06M & 133.96M \\
\hline
\multicolumn{3}{c}{Training parameters} \\
\hline
Epochs & 150 & 150 \\
Initial learning rate & $2 \times 10^{-4}$ & $1 \times 10^{-4}$ \\
Warmup epochs & 10 & 10 \\
Global batch size & 2,048 & 1,792 \\
Per-GPU batch size & 512 & 448 \\
Gradient clipping & 1.0 & 1.0 \\
Angular loss candidate count & 1,024 & 1,024 \\
False positive penalty & 1.0 & 1.0 \\
False negative penalty & 0.2 & 0.2 \\
\hline
\end{tabular*}
\endgroup
\end{table}

\section{Model Architecture and Training Setup}
\label{sec:model-and-training}

 Our model uses a Transformer encoder followed by a classifier, without a decoder. The input is an $L \times 4$ matrix of stellar coordinate features $(x,y,r,\theta)$, projected with a learned $4 \times d$ weight matrix to an $L \times d$ feature matrix. The model dimension $d$ is 800 for the $30\degr$--$100\degr$ model and 1,280 for the $10\degr$--$35\degr$ model. Fixed sinusoidal positional encodings are added to these features. Since stars are ordered from bright to faint, the encodings represent brightness rank rather than image coordinates.

Each encoder layer contains multi-head self-attention followed by a two-layer feed-forward network. The $30\degr$--$100\degr$ and $10\degr$--$35\degr$ models use eight and ten encoder layers, respectively, with feed-forward dimensions of $800\rightarrow1,200\rightarrow800$ and $1,280\rightarrow1,920\rightarrow1,280$.

\begin{figure}
\centering
\includegraphics[trim=100bp 60bp 100bp 20bp,clip,width=0.56\hsize]{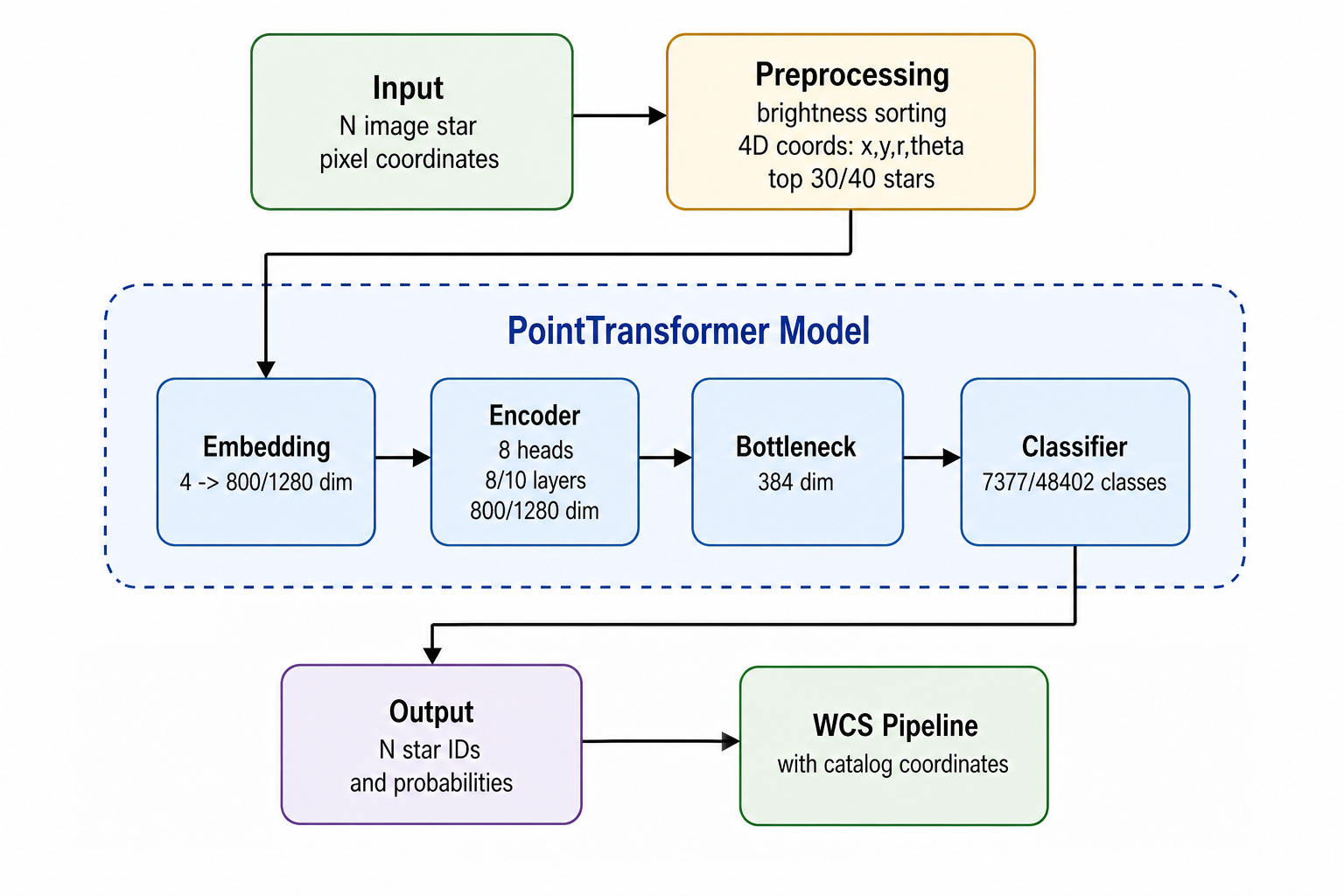}
\caption{Model and WCS front-end workflow. Detected image stars ordered by brightness are converted into $(x, y, r, \theta)$ sequences, passed through the Transformer, classified into catalog or false-star labels, de-duplicated, mapped back to catalog coordinates, and then used for WCS fitting.}
\Description{Flowchart showing brightness-sorted star coordinates passing through embedding, encoder blocks, a bottleneck, and a classifier. Predicted star IDs and probabilities feed a WCS fit using catalog coordinates.}
\label{fig:model-workflow}
\end{figure}

The $L \times d$ encoder output passes through a learned $d \times 384$ projection, yielding an $L \times 384$ bottleneck representation that reduces classifier parameters, especially for the $10\degr$--$35\degr$ model. A learned $384 \times V$ projection produces $L \times V$ logits, followed by softmax to obtain class probabilities for each input star. For the two models, $V$ is 7,377 or 48,402, respectively. The output classes comprise catalog stars and a false-star class. Inputs with fewer than the maximum number of stars are padded at the end, and padded positions are excluded from the loss and accuracy calculation. Figure~\ref{fig:model-workflow} shows the model and downstream workflow, and Table~\ref{tab:parameter-summary} lists the configurations.

The base models minimize $L=L_{\mathrm{CE}}+L_{\mathrm{dir}}$, combining multiclass cross-entropy with an auxiliary loss. Here, $L_{\mathrm{CE}}=-M^{-1}\sum_{i:y_i\neq-1}\log p_{i,y_i}$, where $M$ is the number of non-padding positions, $y_i$ is the correct class, and $p_{i,y_i}$ is its full-output softmax probability. False-star positions are included, whereas padding positions are excluded. The auxiliary loss is $L_{\mathrm{dir}}=M^{-1}\sum_{i:y_i\neq-1}\sum_{c\in C_i}q_{ic}d_{ic}$, the probability-weighted mean separation penalty over non-padding positions. Here, $C_i$ contains the 1,024 classes with the largest logits at position $i$, $q_{ic}$ is the probability assigned to candidate class $c$ by a second softmax restricted to $C_i$, and $d_{ic}$ is its separation penalty relative to the true class $y_i$. For a real target $y_i$ and real candidate $c$, the separation penalty is $d_{ic}=(1-\mathbf{u}_{y_i}\mathbin{\cdot}\mathbf{u}_c)/2=\sin^2(\theta_{ic}/2)$, where $\mathbf{u}_{y_i}$ and $\mathbf{u}_c$ are unit vectors pointing toward their catalog sky positions and $\theta_{ic}$ is their angular separation. Predicting a real catalog source for a false detection incurs a penalty of 1.0, predicting the false-star class for a real source incurs 0.2, and correctly predicting a false star incurs zero.

The training uses BF16 mixed precision. Both models are trained with PyTorch DistributedDataParallel on four NVIDIA RTX 4090 GPUs, each with 24 GB memory. The software environment includes CUDA 12.2 and PyTorch 2.5.1. Table~\ref{tab:parameter-summary} summarizes the main training hyperparameters.

After 150 epochs, the logged validation accuracy on the simulated validation set drawn from the same distribution is 96.5\% for the $30\degr$--$100\degr$ model and 97.3\% for the $10\degr$--$35\degr$ model. This validation accuracy is measured as per-position classification accuracy: the total number of correct predictions at non-padding input positions divided by the total number of such positions across the evaluated set. False-star positions are included, and no confidence sorting or top-k selection is applied. The downstream WCS metrics are defined separately in Section~\ref{sec:wcs-configuration}.

\section{Star Identification and WCS Performance on Real Data}
\label{sec:wcs-benchmark}

\begin{figure}
\centering
\includegraphics[width=0.475\linewidth]{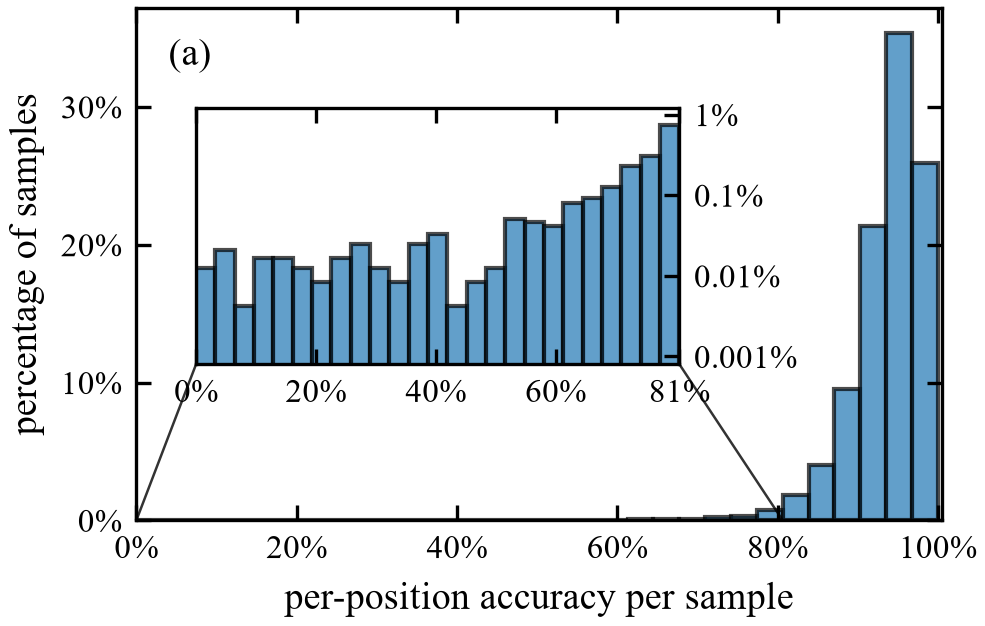}
\includegraphics[width=0.475\linewidth]{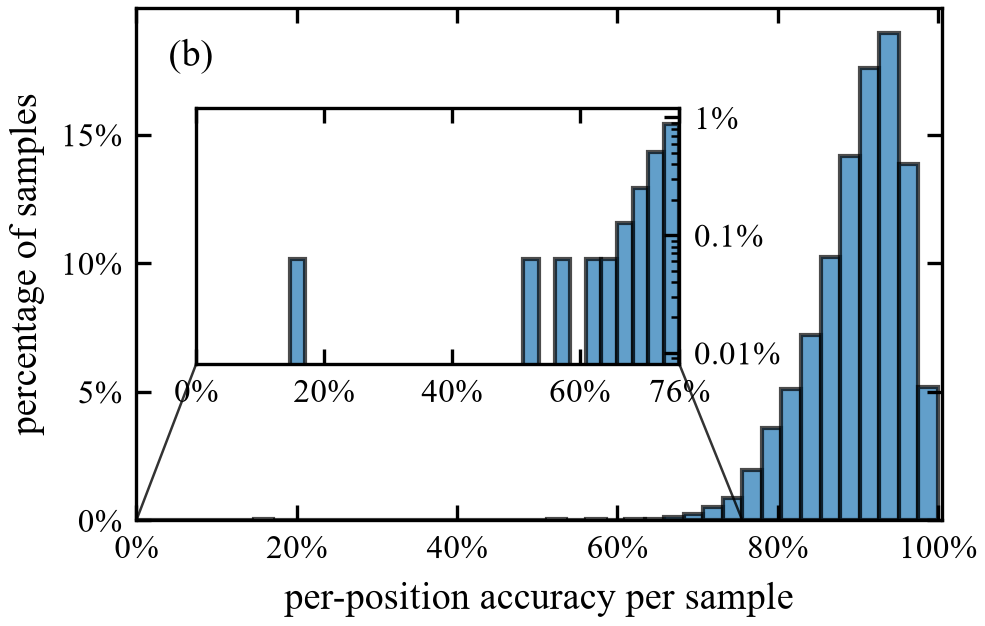}
\caption{Per-position classification accuracy distributions on real data. Panel (a): Meteor-monitoring samples. Panel (b): TESS samples.}
\Description{Two histograms show per-position accuracy per image for the meteor-monitoring and TESS datasets. Both cluster near the high-accuracy end. Insets magnify the low-frequency tails.}
\label{fig:realdata-accuracy}
\end{figure}

\begin{table}
\caption{WCS benchmark results on meteor-monitoring (M3) and TESS images.}
\label{tab:realdata-wcs-results}
\centering
\small
\setlength{\tabcolsep}{2.5pt}
\begin{tabular*}{\textwidth}{@{\extracolsep{\fill}}lccccccc@{}}
\hline\hline
Metric & \multicolumn{2}{c}{Transformer+tweak2} & \multicolumn{5}{c}{Astrometry.net} \\
\cline{2-3} \cline{4-8}
 & $30\degr$--$100\degr$ & $10\degr$--$35\degr$ & $30\degr$--$100\degr$ & $10\degr$--$35\degr$ & $10\degr$--$35\degr$ & $10\degr$--$35\degr$ & $10\degr$--$35\degr$ \\
 & M3 & TESS & M3 & TESS & TESS & TESS & TESS \\
 & & & & (40 stars) & (60 stars) & (80 stars) & (100 stars) \\
\hline
WCS returned samples & 22081/24002 & 1571/1581 & 16991/24002 & 1566/1581 & 1581/1581 & 1581/1581 & 1581/1581 \\
WCS matched samples & 16469/24002 & 1289/1581 & 3893/24002 & 1185/1581 & 1361/1581 & 1396/1581 & 1388/1581 \\
\shortstack[l]{Median runtime of\\successful runs (s)} & 0.34 & 0.68 & 1.13 & 1.43 & 1.47 & 1.49 & 1.50 \\
\shortstack[l]{Median runtime of\\failed runs (s)} & 0.13 & 0.45 & 2.76 & 16.85 & --- & --- & --- \\
Median pixel residual (pixels) & 0.68 & 0.28 & 1.12 & 0.39 & 0.35 & 0.33 & 0.33 \\
\shortstack[l]{Median per-sample astrometric\\fit RMS (pixels)} & 0.90 & 0.40 & 1.91 & 0.40 & 0.40 & 0.40 & 0.42 \\
\hline
\end{tabular*}
\par\smallskip
\begin{minipage}{\textwidth}\footnotesize
NOTE. The denominator for both WCS returned samples and WCS matched samples is the total number of samples in the dataset.
\end{minipage}

\end{table}

We evaluate the trained models through downstream WCS benchmarks and complementary star identification tests. In this section, we report real-data per-position classification accuracy and compares WCS performance with Astrometry.net on meteor-monitoring and TESS images. Section~\ref{sec:recognition-and-ablation} presents controlled simulation tests, multi-lens tests, and ablation tests to assess robustness and the contributions of model components. Section~\ref{sec:proper-motion-and-lens-systematics} examines the effects of stellar proper motion, known lens distortion correction, and lens vignetting. 

\subsection{Observational Datasets}
\label{sec:observational-datasets}

The real data test for the $30\degr$--$100\degr$ model uses 24,002 meteor-monitoring samples from four stations and 15 wide-field cameras of the Multi-station meteor monitoring (M3) system \citep{10.1117/1.JATIS.10.4.044003,Li_2024}.
At each station, three or four fixed-pointing cameras jointly cover the sky above an elevation of approximately $20\degr$ \citep{Li_2024}.
Although the cameras do not track, Earth's rotation carries different celestial fields through their FOV during each night.
The data collected from May to December cover most of the northern celestial sky observable from these station locations.
The data used in this work are acquired from May to December 2024, with an FOV of approximately $77\degr \times 51\degr$. Excluding the defocused outliers, the stellar FWHM is typically $\sim4$ arcmin \citep{Li_2024}
, corresponding to approximately 1.5--1.7 pixels for this detector and FOV. The images are therefore marginally undersampled. Such undersampling is common in wide-field camera systems, which have larger relative apertures (smaller focal ratios) than astronomical telescopes, producing compact stellar images relative to their coarse angular pixel scales. 
 No dark and flat-field correction were applied to M3 images.
Star detection for these samples is performed using DAOStarFinder with strict parameters, so the real samples contain substantial dropped-star effects.

The real data test for the $10\degr$--$35\degr$ model uses 1,581 images from the TESS mission, accumulated by its 16 CCDs in about 100 observing sectors. Both dark and flat-field correction have been applied to TESS images. Each image contains $2,048 \times 2,048$ pixels and covers a field of view of about $12\degr$ \citep{10.1117/1.JATIS.1.1.014003,10.1117/12.2233418}. The TESS images are likewise undersampled: at nominal focus, 50\% of the ensquared energy is contained within one $15~\mu\mathrm{m}$ pixel, corresponding to 0.35 arcmin \citep{10.1117/1.JATIS.1.1.014003}. Stars are extracted with SExtractor and sorted by photometric flux after simple aperture photometry. Their coordinates are then fed to the model.

\subsection{Benchmark Configuration and Metrics}
\label{sec:wcs-configuration}

The WCS benchmark uses the meteor-monitoring and TESS datasets described in Sect.~\ref{sec:observational-datasets} and evaluates the downstream WCS results. Before WCS fitting, we also evaluate the Transformer predictions at all non-padding input positions using the per-position classification accuracy defined in Section~\ref{sec:model-and-training}. Both pipelines use the same input star coordinates and the same FOV bounds. Astrometry.net uses index files from \texttt{index-4107} to \texttt{index-4119}. According to the official Astrometry.net index-scale table and 4100-series build record\footnote{\url{https://astrometry.net/doc/readme.html\#getting-index-files}; \url{https://data.astrometry.net/4100/README}}, indices 4107--4110 use four-star features spanning $0.37\degr$--$1.42\degr$, while indices 4111--4119 use three-star features spanning $1.42\degr$--$33.33\degr$. This broad scale range covers both datasets, and Astrometry.net internally selects the features used for each field. Neither Astrometry.net nor the Transformer pipeline uses a celestial center prior. Both pipelines are limited to one CPU core, and the Transformer model is also run on CPU. The final WCS model uses TAN projection with third-order SIP distortion in both pipelines.

The Transformer pipeline predicts catalog IDs, removes duplicate catalog matches, queries the catalog coordinates, and fits a WCS using the same \texttt{tweak2} algorithm as Astrometry.net \citep{Lang_2010} for a more direct comparison. In this benchmark, all catalog-resolved, de-duplicated candidates are sent to the WCS fitting step. Fields with fewer than 12 catalog-resolved candidates are not fitted. Starting from an all-candidate third-order SIP initialization, \texttt{tweak2} performs its internal matching and annealed optimization from first to third order and returns forward and inverse third-order SIP terms. We use a field jitter of 10 pixels, a reference-catalog jitter of 1 arcsec, a distractor fraction of 0.25, and a log-odds bailout of $\ln(10^{-100})$. Transformer confidence is used only to order candidates and retain the highest-confidence prediction for each duplicate catalog ID, not as a fitting weight. No additional residual-based sigma clipping is applied. Astrometry.net used all input stars and applied its built-in verification before returning a WCS result.

The benchmark recorded five downstream quantities: whether a WCS result is produced, the fraction of samples in which all evaluated stars are matched within a 3-pixel threshold, the total runtime (including WCS fitting), the pixel residual for every evaluated star, and the per-sample astrometric fit RMS. 
Runtime statistics are reported separately for successful and failed runs. For consistency with the per-sample run of Astrometry.net, the Transformer pipeline is reloaded for every sample, and the loading time is included in the reported runtime. Pixel-residual and fit-RMS statistics use WCS solutions returned by each pipeline. Pixel residuals are calculated for all evaluated stars in these samples, including stars not used in the WCS fit, whereas the per-sample fit RMS is calculated using only the stars  in the final WCS fit. 

\subsection{Star ID Accuracy}
\label{sec:realdata-recognition}

For the meteor-monitoring data, the predicted hybrid-catalog source ID or false-star class is compared directly with the ground-truth class at every non-padding input position. The $30\degr$--$100\degr$ model correctly classifies 679,366 of 715,192 non-padding input positions, giving an accuracy of 95.0\%. Figure~\ref{fig:realdata-accuracy}(a) shows the corresponding per-sample distribution.

For TESS data, the sky positions queried from the predicted catalog IDs are compared with the positions calculated from the WCS in the file headers \citep{10.1117/12.2233418}. A prediction is considered correct if the angular distance is less than the equivalent of 2 pixels, about 0.012 $\degr$. This tolerance accommodates source extraction, saturation, and centroiding errors in the simple SExtractor and aperture photometry workflow. It is much smaller than the typical separation between different stars in the 48,401-star catalog.
The $10\degr$--$35\degr$ model correctly identifies 57,494 of 63,240 input positions, giving an accuracy of 90.9\%. Figure~\ref{fig:realdata-accuracy}(b) shows the corresponding per-sample distribution.

\subsection{WCS Results}
\label{sec:wcs-results}

\begin{figure}
\centering
\includegraphics[trim=1.44bp 1.92bp 1.92bp 0.96bp,clip,width=0.331\linewidth]{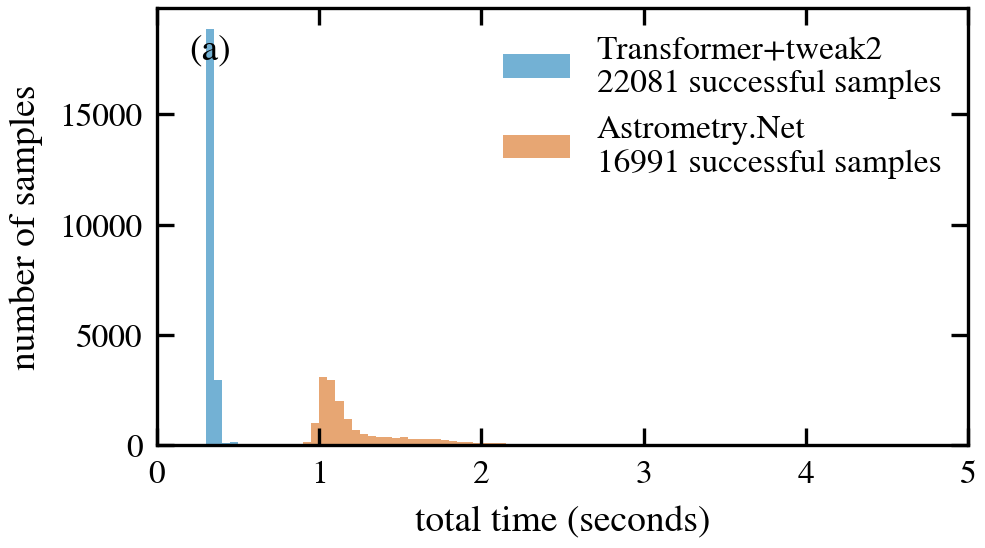}%
\hfill%
\includegraphics[trim=1.20bp 1.44bp 1.68bp 0.96bp,clip,width=0.331\linewidth]{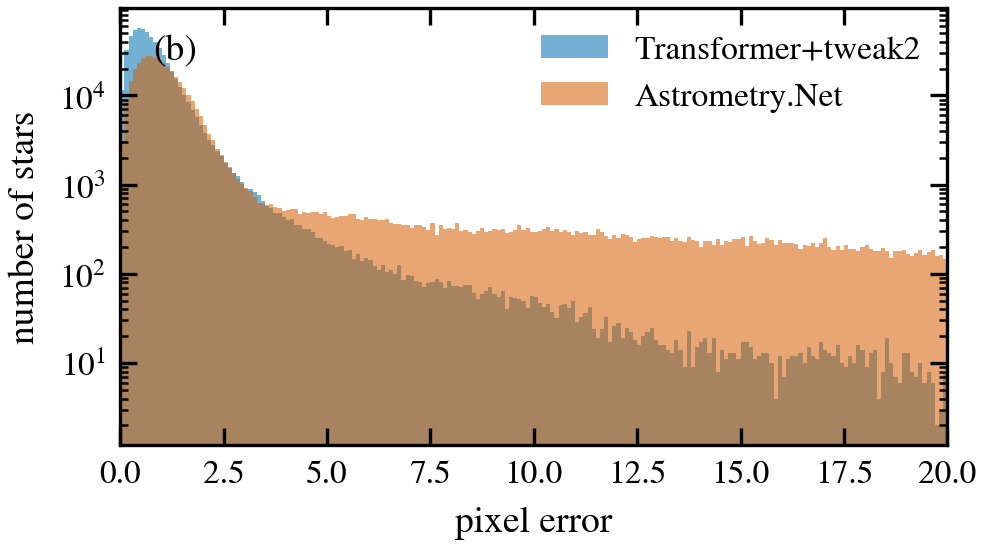}%
\hfill%
\includegraphics[trim=1.20bp 3.36bp 0.96bp 1.20bp,clip,width=0.331\linewidth]{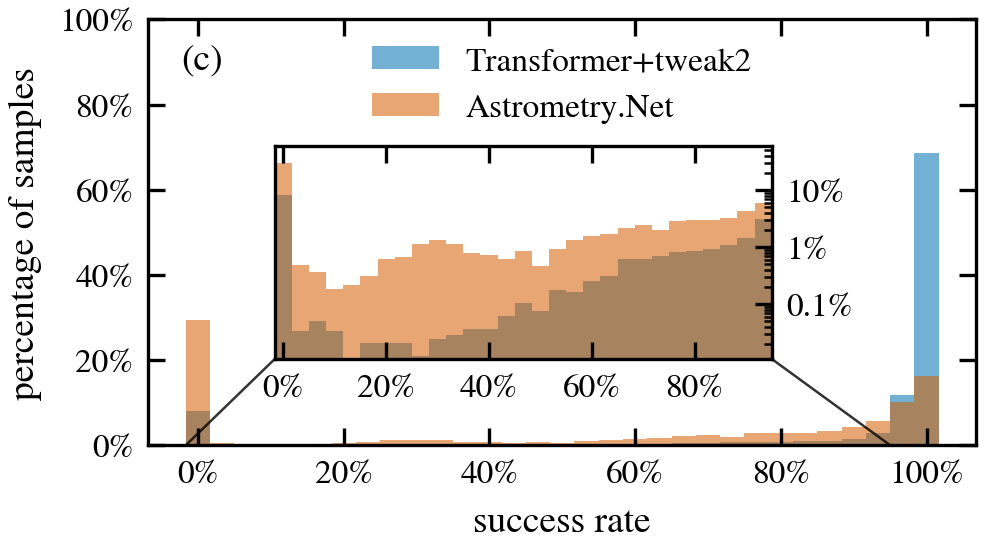}
\caption{WCS benchmark results on real meteor-monitoring data, comparing Transformer+tweak2 with Astrometry.net. Panel (a): Runtime distribution for successful WCS solutions. Panel (b): Pixel residual distribution. The residual is evaluated for all stars in each sample, including stars not used in the final WCS fit. Panel (c): Distribution of star matching success rates.}
\Description{Three overlaid histograms compare the two pipelines on meteor-monitoring images. Transformer+tweak2 has a shorter runtime peak, fewer large pixel errors, and more samples near a 100 per cent matching rate.}
\label{fig:30-100-wcs-benchmark}
\end{figure}

\begin{figure}
\centering
\includegraphics[trim=1.44bp 1.92bp 1.92bp 0.96bp,clip,width=0.331\linewidth]{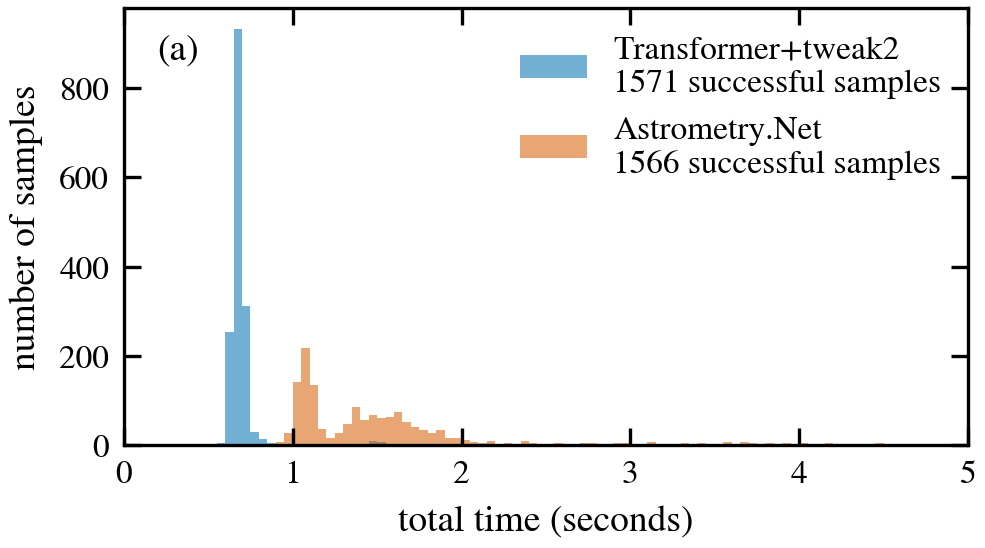}%
\hfill%
\includegraphics[trim=1.20bp 1.44bp 1.68bp 0.96bp,clip,width=0.331\linewidth]{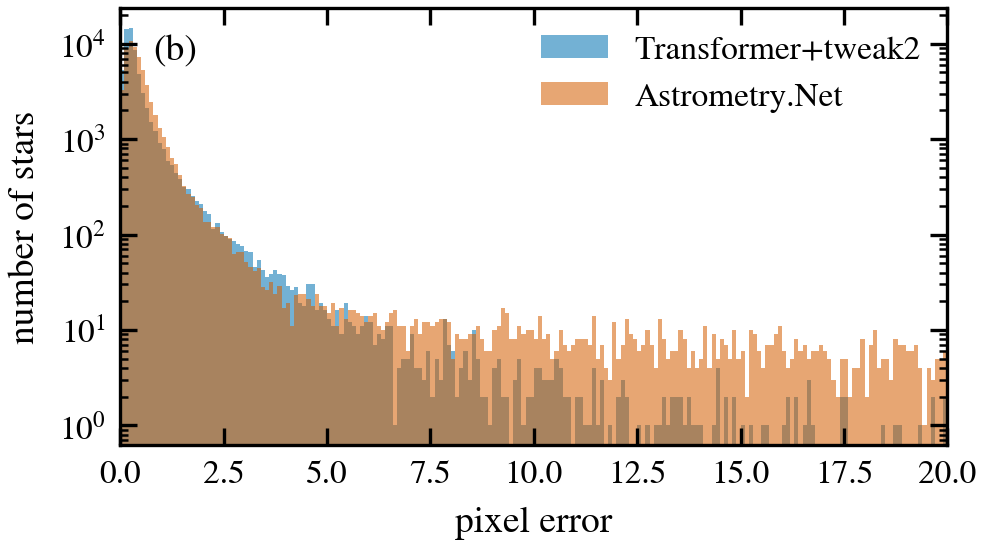}%
\hfill%
\includegraphics[trim=1.20bp 3.36bp 0.96bp 1.20bp,clip,width=0.331\linewidth]{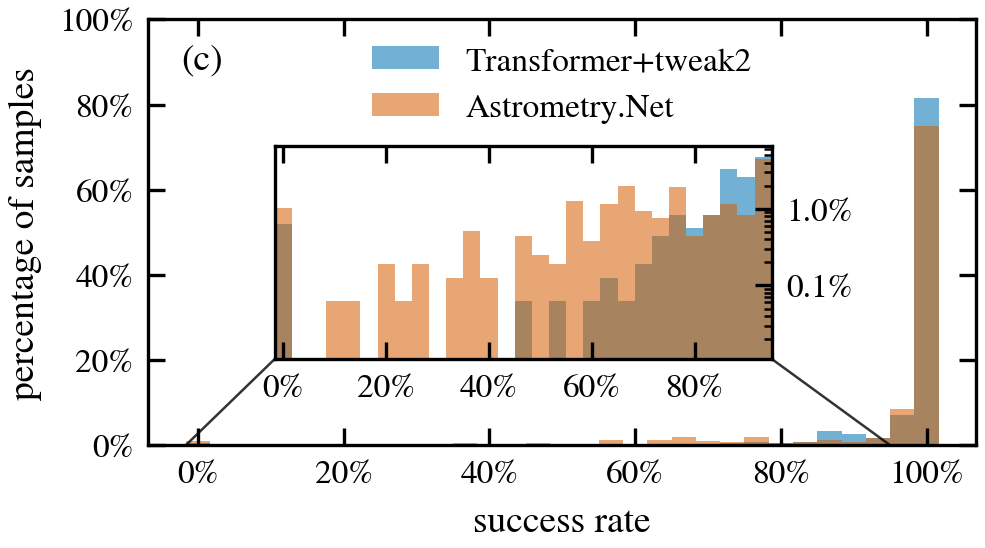}
\caption{WCS benchmark results on TESS samples (with 40 input stars), comparing Transformer+tweak2 with Astrometry.net. Panel (a): Runtime distribution for successful WCS solutions. Panel (b): Pixel residual distribution. The residual is evaluated for all stars in each sample, including stars not used in the final WCS fit. Panel (c): Distribution of star matching success rates.}
\Description{Three overlaid histograms compare the two pipelines on TESS images. Transformer+tweak2 peaks at shorter runtimes. Both concentrate at small pixel errors and high matching rates.}
\label{fig:10-35-wcs-benchmark}
\end{figure}

Table~\ref{tab:realdata-wcs-results} summarizes the WCS benchmark results. Figures \ref{fig:30-100-wcs-benchmark} and \ref{fig:10-35-wcs-benchmark} show corresponding distributions of runtime, pixel residuals, and star matching rates. 
For M3 data, Transformer+tweak2 yields WCS solutions in 22,081 of 24,002 samples, compared with 16,991 of 24,002 samples returned by Astrometry.net. For TESS data, the corresponding numbers are 1,571/1,581 and 1,566/1,581, respectively. For successful solutions, Transformer+tweak2 achieves median runtimes of 0.34 s on M3 and 0.68 s on TESS, compared with 1.13 s and 1.43 s for Astrometry.net, respectively. For failed runs, the corresponding medians are 0.13 s and 0.45 s for Transformer+tweak2, and 2.76 s and 16.85 s for Astrometry.net. 
Transformer+tweak2 therefore maintains subsecond median runtimes in all cases.
The much longer runtimes in the failed cases by Astrometry.net is due to its continued search for additional candidate matches when no acceptable solution is found.
For M3 data, the median per-sample astrometric fit RMSs are 0.90 pixels for Transformer+tweak2 and 1.91 pixels for Astrometry.net. For TESS data,  both tools yield an RMS of 0.40 pixels.

The TESS test results presented above are obtained with 40 input stars, whereas Astrometry.net can accept a larger list of detections. To enable a more comprehensive comparison, we also test the Astrometry.net pipeline with 60, 80, and 100 input stars on the TESS dataset and the results are also listed in Table~\ref{tab:realdata-wcs-results}. The number of fully matched samples for Astrometry.net increases from 1,185 to 1,361--1,396 out of 1,581 samples. As the number of input stars increases from 40 to 100, the median runtime of successful Astrometry.net runs increases slightly from 1.43 to 1.50 s, while the median pixel residual decreases from 0.39 to 0.33 pixels. Transformer+tweak2 is approximately 2.1--2.2 times as fast as Astrometry.net for successful solutions, with a median pixel residual of 0.28 pixels compared with 0.33--0.39 pixels for Astrometry.net.

In summary, with the same number of input stars, Transformer+tweak2 produces WCS solutions with lower median runtime and pixel residuals than Astrometry.net for both meteor-monitoring and TESS samples, as well as lower fit RMS for meteor-monitoring samples. Astrometry.net results show a clear high-residual tail in the pixel-residual distribution and a smaller fraction of successfully matched samples (Figures~\ref{fig:30-100-wcs-benchmark} and~\ref{fig:10-35-wcs-benchmark}).

\section{Tests}
\label{sec:tests}

\subsection{Star Identification and Ablation Tests}
\label{sec:recognition-and-ablation}

The star identification experiments consist of controlled simulation tests, multi-lens sample tests, and ablation tests. Controlled simulation tests examine robustness under controlled changes in FOV, star count, false star rate, dropped star rate, photometric ordering noise, and width-to-height ratio. The multi-lens tests evaluate generalization to distortion from real photographic lenses.

The star identification tests use the per-position classification accuracy defined in Section~\ref{sec:model-and-training}. For TESS, prediction correctness is determined using the positional tolerance described in Section~\ref{sec:realdata-recognition}.

\subsubsection{Controlled Simulation Tests}
\label{sec:controlled-simulation}

Controlled simulation tests are generated with the same simulation framework used for training, but with one or two variables explicitly scanned. Each condition typically contains about 50,000 samples. The model predictions at every non-padding input position are compared directly with the simulated ground-truth classes.

\begin{figure}
\centering
\includegraphics[trim=1.68bp 1.68bp 0.72bp 1.44bp,clip,width=0.331\linewidth]{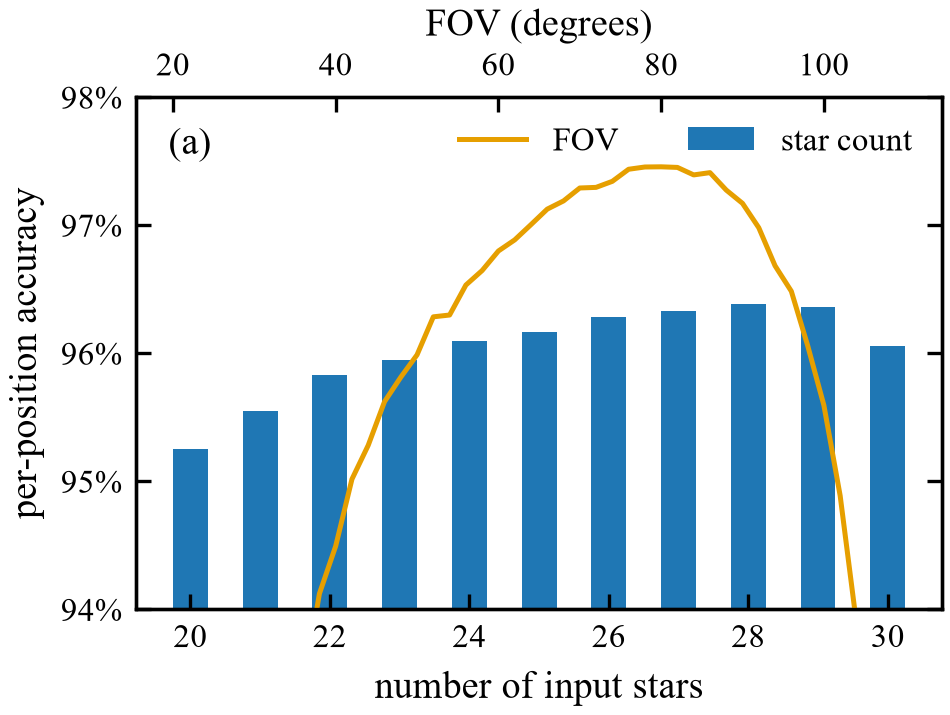}%
\hfill%
\includegraphics[trim=1.68bp 1.68bp 1.44bp 1.68bp,clip,width=0.331\linewidth]{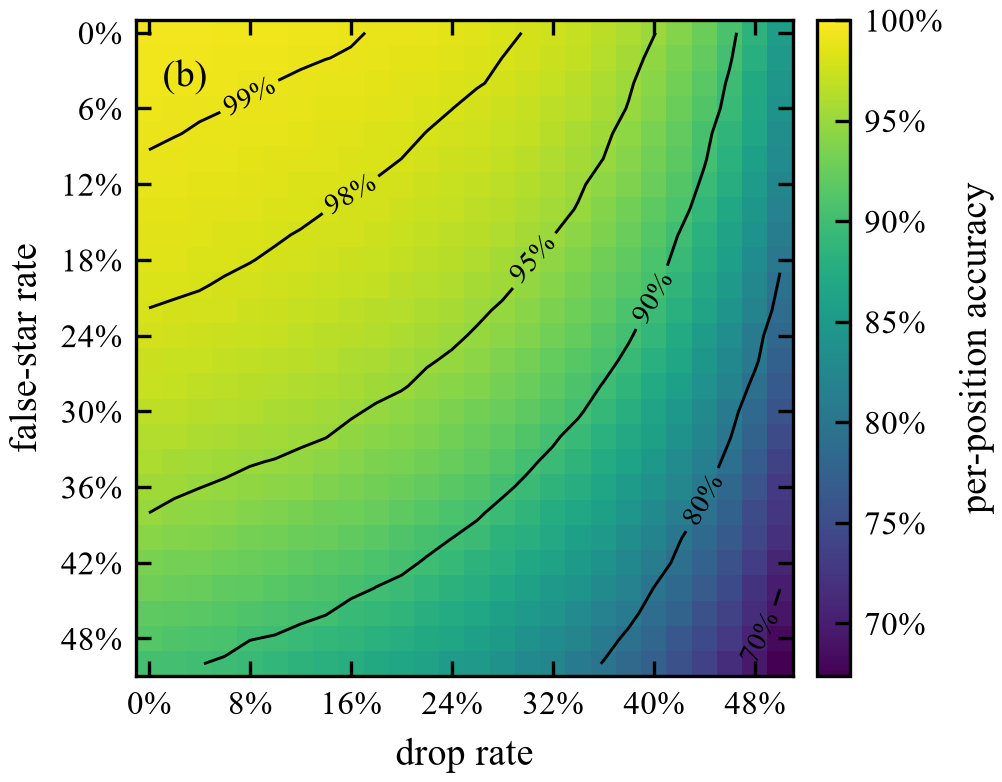}%
\hfill%
\includegraphics[trim=1.68bp 1.68bp 0.72bp 1.44bp,clip,width=0.331\linewidth]{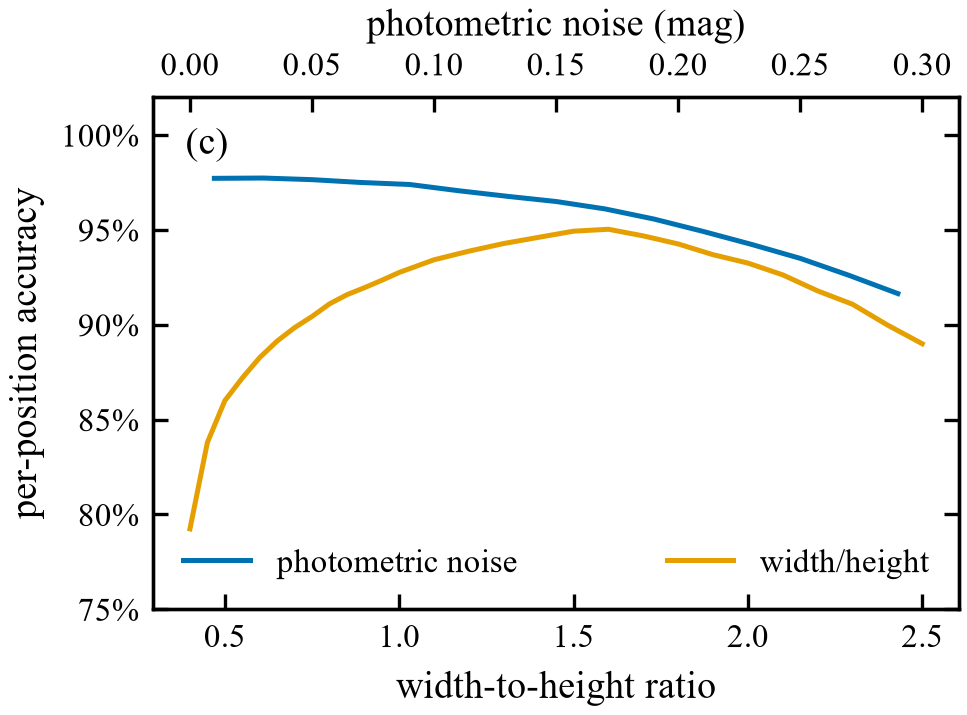}
\caption{Controlled simulation results for the $30\degr$--$100\degr$ model. Panel (a): Per-position classification accuracy versus star count and FOV. Panel (b): The accuracy under false-star and dropped-star perturbations. Panel (c): The accuracy under magnitude ordering noise and width-to-height ratio changes.}
\Description{Three panels show the wide-field model under simulated perturbations. Accuracy varies with field of view and star count, falls as more stars are false or dropped, and decreases with magnitude noise. The width-to-height ratio curve peaks between the tested extremes.}
\label{fig:30-100-controlled-simulation}
\end{figure}

For the $30\degr$--$100\degr$ model, per-position accuracy ranges from 94.5\% to 97.5\% over the $40\degr$--$90\degr$ FOV range. As the number of input stars increases from 20 to 30, accuracy rises from 95.3\% to 96.1\%, as shown in Figure~\ref{fig:30-100-controlled-simulation}(a). With false-star and dropped-star rates each at 20\%, the accuracy is 96.6\%, as shown in panel (b). Per-position accuracy decreases from 97.7\% in the 0.00--0.02 mag bin to 91.6\% in the 0.28--0.30 mag bin of the realized magnitude-noise standard deviation. The width-to-height ratio scan peaks at about 95.0\% near 1.5 and declines toward the tested extremes, as shown in panel (c).

\begin{figure}
\centering
\includegraphics[trim=1.68bp 1.68bp 0.72bp 1.44bp,clip,width=0.331\linewidth]{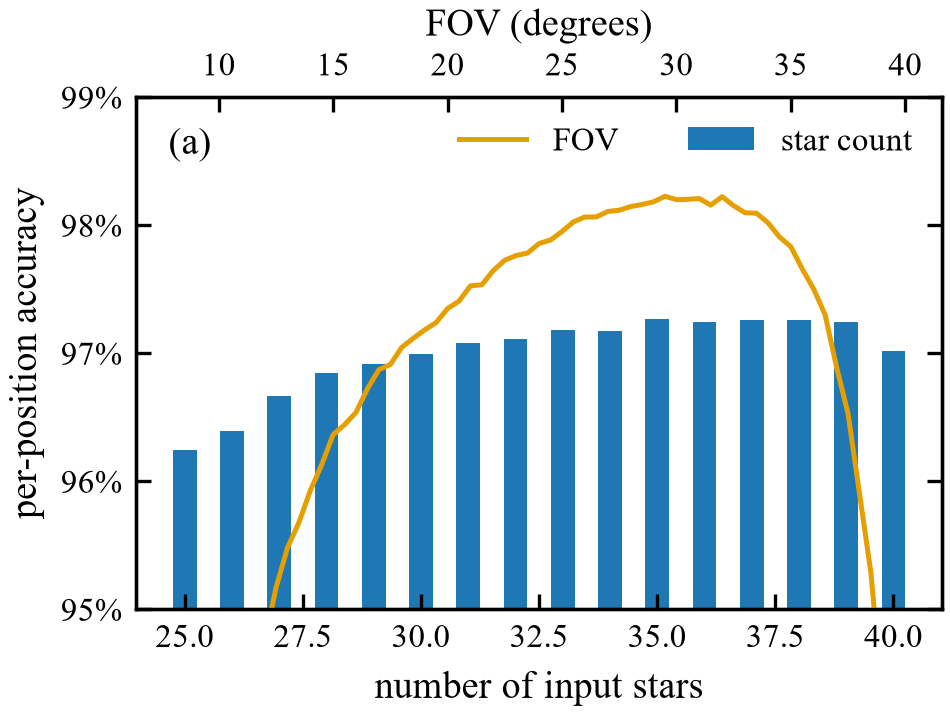}%
\hfill%
\includegraphics[trim=1.68bp 1.68bp 1.44bp 1.68bp,clip,width=0.331\linewidth]{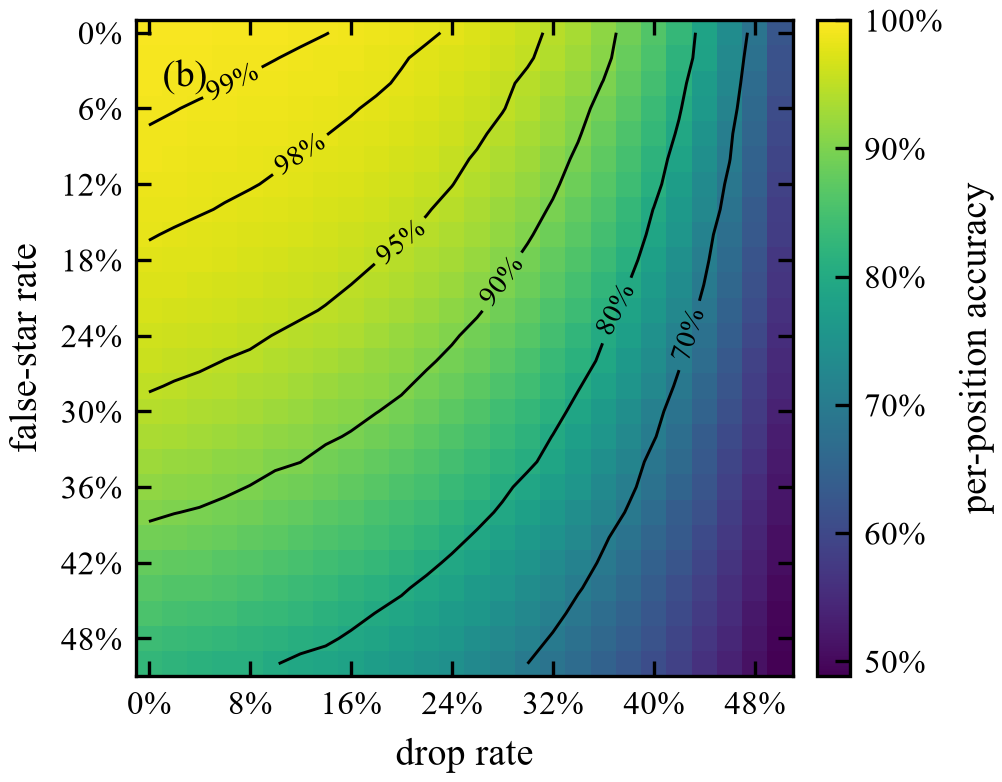}%
\hfill%
\includegraphics[trim=1.68bp 1.68bp 0.72bp 1.44bp,clip,width=0.331\linewidth]{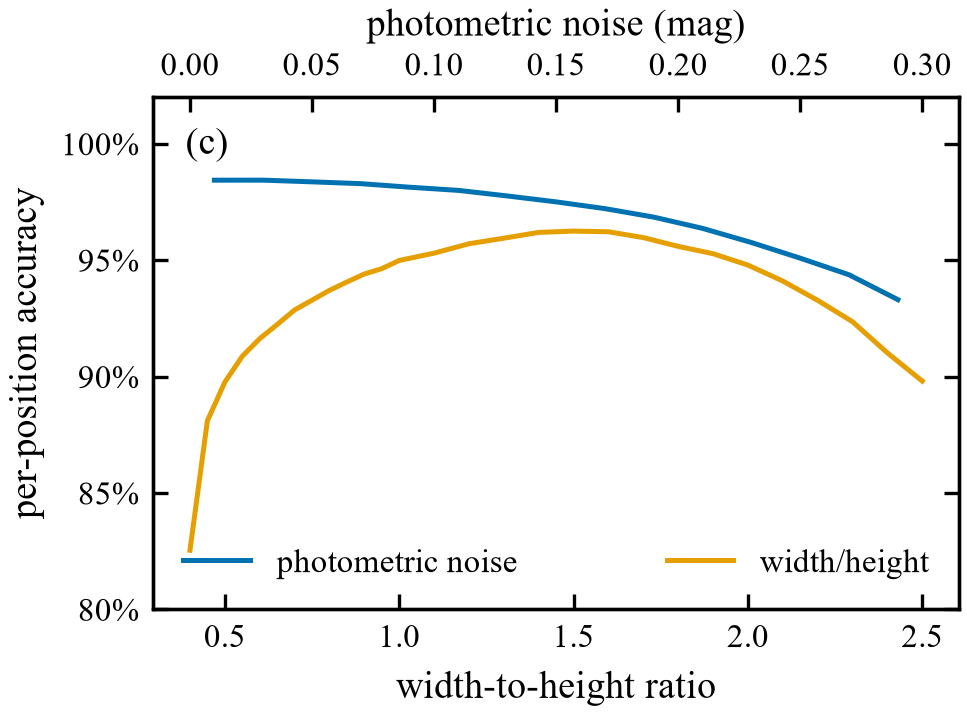}
\caption{Controlled simulation results for the $10\degr$--$35\degr$ model. Panel (a): Per-position classification accuracy versus star count and FOV. Panel (b): The accuracy under false-star and dropped-star perturbations. Panel (c): The accuracy under magnitude ordering noise and width-to-height ratio changes.}
\Description{Three panels show the medium-field model under simulated perturbations. Accuracy rises then levels off with star count, falls as more stars are false or dropped, and decreases with magnitude noise. Extreme image width-to-height ratios reduce accuracy.}
\label{fig:10-35-controlled-simulation}
\end{figure}

For the $10\degr$--$35\degr$ model, per-position accuracy ranges from 95.9\% to 98.2\% over approximately $14\degr$--$36\degr$. Across 25--40 input stars, accuracy increases from 96.2\% to 97.0\%, as shown in Figure~\ref{fig:10-35-controlled-simulation}(a). Under 16\% false stars and 20\% dropped stars, the accuracy is 95.2\%, as shown in panel (b). Per-position accuracy decreases from 98.4\% in the 0.00--0.02 mag bin to 93.3\% in the 0.28--0.30 mag bin of the realized magnitude-noise standard deviation. The width-to-height ratio scan peaks at about 96.2\% near 1.5 and declines toward the tested extremes, as shown in panel (c).

The models retain high identification accuracy over the tested magnitude-noise range, although accuracy decreases as the noise increases. This sensitivity is consistent with the contribution of brightness ordering and positional encoding shown by the ablation tests in Table~\ref{tab:ablation-results}. The improvement with more input stars suggests that the Transformer benefits from additional geometric constraints. The degradation under extreme aspect ratios and simultaneous high false and dropped star rates identifies boundary conditions that should be handled by quality control in real deployments.

\subsubsection{Multi-Lens Sample Tests}
\label{sec:multi-lens}

The multi-lens sample tests use Python \texttt{lensfunpy} to read lens parameters and distortion models from the lensfun database\footnote{\url{https://lensfun.github.io/}}. For each lens, the maximum supported sensor size and maximum aperture in the database are used by default, while for zoom lenses, every focal length provided by the database is tested separately. Samples are selected based on horizontal FOV: the $30\degr$--$100\degr$ test contains 1,777 lens and focal length combinations, and the $10\degr$--$35\degr$ test contains 1,705 combinations. The width-to-height ratio is fixed at 3:2, a common value for professional cameras.

Each model is evaluated on 10,000 generated star samples for each lens and focal-length combination. The distributions of false stars, dropped stars, coordinate noise, and magnitude ordering noise follow the same settings as in training. However, the distortion model is not the parameterized $k_1$/$k_2$ model used by the training generator. Instead, it uses the pixel-wise distortion maps provided by the lensfun database. This test lies between controlled simulation and real image evaluation: star detection errors remain controlled, but the lens distortion comes from a real photographic lens database.

\begin{figure}
\centering
\includegraphics[width=0.475\linewidth]{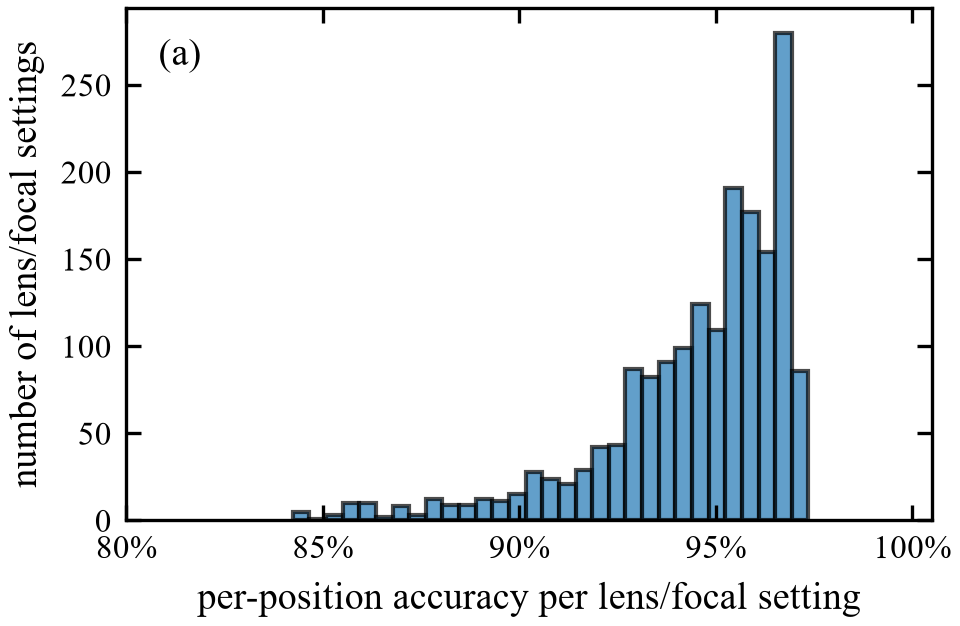}
\includegraphics[width=0.475\linewidth]{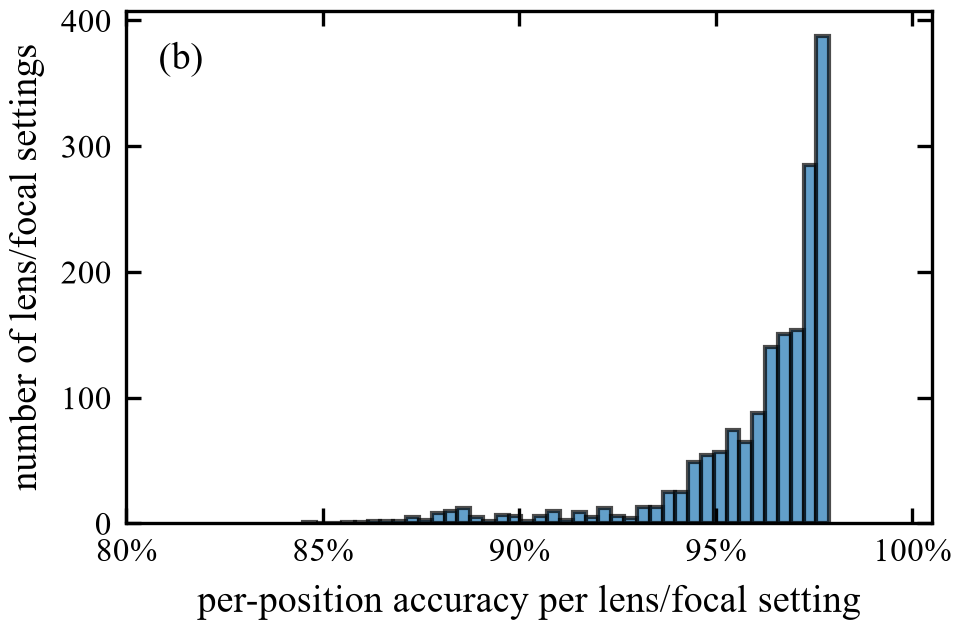}
\caption{Multi-lens per-position classification accuracy distributions. Panel (a): Distribution for the $30\degr$--$100\degr$ model. Panel (b): Distribution for the $10\degr$--$35\degr$ model.}
\Description{Two histograms count lens and focal-length settings by per-position accuracy. For both models, most settings cluster near the high-accuracy end, with a tail toward lower accuracies.}
\label{fig:lensfun-accuracy}
\end{figure}

Across all non-padding positions in the multi-lens samples, the $30\degr$--$100\degr$ and $10\degr$--$35\degr$ models achieve accuracies of 94.5\% and 96.1\%, respectively. Figure~\ref{fig:lensfun-accuracy}(a) and (b) show the distributions obtained by calculating the same metric separately for each lens and focal-length combination.

These results indicate that the models do not merely fit the parameterized distortion used by the training generator, but can maintain high star identification accuracy under common photographic lens distortions. The experiment shows that these models can be applied to real images from a wide variety of lenses, even when the exact lens parameters are not included in the training set.

\subsubsection{Ablation Tests}
\label{sec:ablation}

An ablation test measures the contribution of a model or training component by removing or changing that component while keeping the other settings unchanged and comparing the resulting performance with that of the base model. The $30\degr$--$100\degr$ ablations use real meteor-monitoring samples and multi-lens samples, while the $10\degr$--$35\degr$ ablation uses TESS samples and multi-lens samples. Each result reports the per-position classification accuracy defined in Section~\ref{sec:model-and-training}.

Table~\ref{tab:ablation-results} summarizes the key $30\degr$--$100\degr$ ablation results. Removing polar-coordinate features, the angular-distance auxiliary loss, or distortion augmentation changes per-position accuracy by approximately 0.5 percentage points or less on either dataset. Fully shuffling the input order and removing positional encoding reduces multi-lens accuracy from 94.5\% to 88.9\% and real-meteor-data accuracy from 95.0\% to 93.8\%. This is the largest ablation effect and indicates that the model uses information from the bright-star-first sequence order and positional encoding.

\begin{table}
\caption{Ablation results for the two models, reported as per-position classification accuracy.}
\label{tab:ablation-results}
\centering
\begingroup
\fontsize{9}{11}\selectfont
\setlength{\tabcolsep}{1.5pt}
\renewcommand{\arraystretch}{1.15}
\begin{tabular*}{0.84\linewidth}{@{\extracolsep{\fill}}lcc@{}}
\hline\hline
Setting & \shortstack{Real-data\\samples} & \shortstack{Multi-lens\\samples} \\
\hline
\multicolumn{3}{c}{$30\degr$--$100\degr$ model} \\
\hline
Base model & 95.0\% & 94.5\% \\
Without polar features & 94.7\% & 94.2\% \\
Cross-entropy loss only & 95.0\% & 94.6\% \\
Without distortion & 95.5\% & 94.8\% \\
Shuffled order, CE loss only & 93.8\% & 88.9\% \\
\hline
\multicolumn{3}{c}{$10\degr$--$35\degr$ model} \\
\hline
Base model & 90.9\% & 96.1\% \\
Without distortion & 91.0\% & 96.3\% \\
\hline
\end{tabular*}
\endgroup
\end{table}

For the $10\degr$--$35\degr$ model, removing distortion augmentation changes TESS accuracy from 90.9\% to 91.0\% and multi-lens accuracy from 96.1\% to 96.3\%. These differences are small under the per-position metric.

\subsection{Effects of Proper Motion and Lens Systematics}
\label{sec:proper-motion-and-lens-systematics}

\subsubsection{Effect of Stellar Proper Motion}
\label{sec:proper-motion}

To quantify the effect of stellar proper motion, we regenerate the Lensfun sample sets after propagating each catalog source from its individual reference epoch to nine observing years: 2005, 2015, 2025, 2035, 2045, 2100, 2200, 2400, and 3000. The test retained 1,777 and 1,705 lens/focal-length configurations for the $30\degr$--$100\degr$ and $10\degr$--$35\degr$ models, respectively, with 2,000 simulated samples per configuration and epoch. Camera orientations and other random perturbations are paired across epochs, and the pretrained models are evaluated without retraining. Accuracy is calculated by directly comparing the predicted and true source identifiers at every non-padding position, including injected false stars.

\begin{figure}
    \centering
    \includegraphics[width=0.60\linewidth]{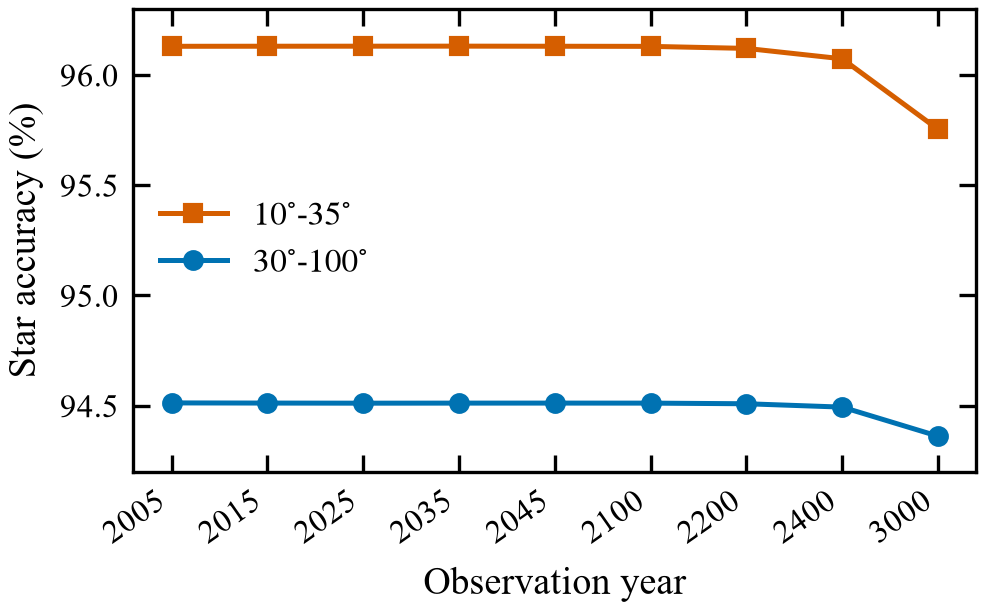}
    \caption{Star accuracy as a function of observation year for the $30\degr$--$100\degr$ and $10\degr$--$35\degr$ models on Lensfun samples.}
    \Description{Two nearly horizontal accuracy curves span observation years 2005 to 3000. The medium-field model stays above the wide-field model, and both decline slightly at the latest epochs.}
\label{fig:proper-motion}
\end{figure}

As shown in Figure~\ref{fig:proper-motion}, the accuracy remains nearly unchanged from 2005 through 2100 and decreases gradually at later epochs. From 2025 to 3000, the accuracy decreases from 94.5\% to 94.4\% for the $30\degr$--$100\degr$ model and from 96.1\% to 95.8\% for the $10\degr$--$35\degr$ model.

Over the 40-year interval from 2005 to 2045, the fastest individual stars can reach pixel-scale displacements. However, for most stars, proper-motion-induced shifts remain two to three orders of magnitude smaller than the degree-scale inter-star geometry that provides the main identification signal in wide-field images. This explains the limited degradation even in the year-3000 stress test and indicates that the models remain usable over practical observing baselines.

\subsubsection{Effect of Known Lens Distortion Correction}
\label{sec:known-distortion-correction}

To test whether distortion correction improves the results of Transformer+tweak2 and Astrometry.net, we generate paired samples using the Lensfun geometric distortion models. All basic data-generation parameters are held fixed within each pair. The only systematic difference is the input coordinate system. In the distorted condition, the two pipelines received the original Lensfun-distorted star coordinates. In the corrected condition, the same coordinates are first mapped back using the known Lensfun distortion model. No vignetting is applied, so this test isolates the effect of geometric coordinate correction.

The test included 1,777 lens/focal-length configurations for the $30\degr$--$100\degr$ model and 1,705 configurations for the $10\degr$--$35\degr$ model, all with available geometric distortion calibrations in the Lensfun database, with 500 samples generated per configuration. Each coordinate condition is processed without retraining by the same Transformer+tweak2 and Astrometry.net pipelines described in Sect.~\ref{sec:wcs-benchmark}. Both pipelines used third-order SIP WCS models and the same 3-pixel evaluation threshold.

\begin{table}
\caption {Results for the Transformer+tweak2 and Astrometry.net pipelines with distorted and distortion-corrected inputs, for both models.}
\label{tab:known-distortion-correction}
\centering
\begingroup
\fontsize{9}{11}\selectfont
\setlength{\tabcolsep}{1.5pt}
\renewcommand{\arraystretch}{1.15}
\begin{tabular*}{0.84\linewidth}{@{\extracolsep{\fill}}lcccc@{}}
\hline\hline
 & \multicolumn{2}{c}{Transformer+tweak2} & \multicolumn{2}{c}{Astrometry.net} \\
\cmidrule(lr){2-3} \cmidrule(lr){4-5}
Metric & Distorted & Corrected & Distorted & Corrected \\
\hline
$30\degr$--$100\degr$ model & & & & \\
WCS success (\%) & 96.0 & 96.1 & 70.2 & 67.6 \\
Median runtime (s) & 0.37 & 0.37 & 1.31 & 1.31 \\
Median pixel residual (pixels) & 0.40 & 0.32 & 0.46 & 0.34 \\
Median astrometric fit RMS (pixels) & 0.50 & 0.40 & 0.61 & 0.40 \\
\hline
$10\degr$--$35\degr$ model & & & & \\
WCS success (\%) & 98.1 & 98.2 & 98.7 & 99.0 \\
Median runtime (s) & 0.78 & 0.78 & 1.38 & 1.36 \\
Median pixel residual (pixels) & 0.39 & 0.36 & 0.43 & 0.40 \\
Median astrometric fit RMS (pixels) & 0.47 & 0.44 & 0.45 & 0.40 \\
\hline
\end{tabular*}
\endgroup
\end{table}

Table \ref{tab:known-distortion-correction} lists the test results. Overall, correcting the distortion slightly improves the performance of both pipelines, except that a lower WCS success rate is observed for Astrometry.net with the $30\degr$--$100\degr$ model. Nevertheless, Transformer+tweak2 retains shorter median runtimes and slightly lower median pixel residuals than Astrometry.net.

\subsubsection{Effect of Lens Vignetting}
\label{sec:lens-vignetting}

To test whether Transformer+tweak2 and Astrometry.net are affected by lens vignetting, we generate paired samples from lens/focal-length configurations with valid Lensfun vignetting calibrations. All basic data-generation parameters are held fixed within each pair. The only systematic difference is whether Lensfun vignetting is applied to the stellar fluxes before the shared photometric perturbations, brightness sorting, and input truncation. In the vignetting condition, the vignetting profile is from the widest calibrated aperture available for that focal length.

Here we use only the subset of configurations from Section~\mbox{\ref{sec:known-distortion-correction}} that also have valid Lensfun vignetting calibrations: 347 of the 1,777 configurations (19.5\%) for the $30\degr$--$100\degr$ model and 287 of the 1,705 configurations (16.8\%) for the $10\degr$--$35\degr$ model. We generate 200 samples per configuration. 
For some lens/focal-length combinations, the calibrated corner attenuation exceeds 0.30 mag, providing a radial systematic perturbation beyond the random magnitude-noise scale used during training. Each condition is processed without retraining by the same Transformer+tweak2 and Astrometry.net pipelines described in Sect.~\ref{sec:wcs-benchmark}.

\begin{table}
\caption {Results for the Transformer+tweak2 and Astrometry.net pipelines using inputs without and with vignetting, for both models.}
\label{tab:lens-vignetting}
\centering
\begingroup
\fontsize{9}{11}\selectfont
\setlength{\tabcolsep}{1.5pt}
\renewcommand{\arraystretch}{1.15}
\begin{tabular*}{0.84\linewidth}{@{\extracolsep{\fill}}lcccc@{}}
\hline\hline
 & \multicolumn{2}{c}{Transformer+tweak2} & \multicolumn{2}{c}{Astrometry.net} \\
\cmidrule(lr){2-3} \cmidrule(lr){4-5}
Metric & No vignetting & With vignetting & No vignetting & With vignetting \\
\hline
$30\degr$--$100\degr$ model & & & & \\
WCS success (\%) & 96.1 & 96.1 & 65.8 & 73.3 \\
Median runtime (s) & 0.37 & 0.37 & 1.28 & 1.27 \\
Median pixel residual (pixels) & 0.40 & 0.39 & 0.47 & 0.46 \\
Median astrometric fit RMS (pixels) & 0.50 & 0.49 & 0.62 & 0.62 \\
\hline
$10\degr$--$35\degr$ model & & & & \\
WCS success (\%) & 98.2 & 98.1 & 99.5 & 99.5 \\
Median runtime (s) & 0.79 & 0.79 & 1.38 & 1.37 \\
Median pixel residual (pixels) & 0.38 & 0.38 & 0.42 & 0.42 \\
Median astrometric fit RMS (pixels) & 0.46 & 0.46 & 0.44 & 0.44 \\
\hline
\end{tabular*}
\endgroup
\end{table}

Table \ref{tab:lens-vignetting} lists the test results. Generally, vignetting has only a small effect on Transformer+tweak2 for both models, while modestly increases the WCS success rate of Astrometry.net for the $30\degr$--$100\degr$ model. It is possible that this increase occurs because vignetting changes the brightness ordering so that, after fixed-length input truncation, the retained stars are more concentrated toward the image center, where geometric distortion is weaker, thereby facilitating pattern matching. In practical image preprocessing, geometric distortion correction changes the local pixel scale across the field and may therefore cause the measured stellar brightness to vary radially during photometric extraction, producing an effect similar to lens vignetting. Taken together, the distortion correction test in Section~\ref{sec:known-distortion-correction} and the present vignetting test indicate that distortion correction does not cause a significant degradation in Transformer+tweak2 performance.

\section{Discussion and Conclusions}
\label{sec:discussion-and-conclusions}

This study presents a Transformer-based front end that predicts catalog identifiers from detected star coordinates for WCS initialization. The real-data benchmarks show its practical value for meteor-monitoring images and photometric surveys like TESS
(Section~\ref{sec:wcs-benchmark}; Table~\ref{tab:realdata-wcs-results}).
In brief, Transformer+tweak2 achieves shorter median runtimes (in both successful and failed cases) and lower median pixel residuals than Astrometry.net with the same input configurations.
These results support the advantage of the learned star matching front end. 

Controlled simulations and multi-lens tests provide complementary evidence for the robustness within tested perturbation ranges and generalization from parameterized radial distortion to photographic lens distortion models (Sections~\ref{sec:controlled-simulation} and \ref{sec:multi-lens}). It can be seen that the accuracy decreases under conditions of large photometric noise or an extreme weight-to-height ratio in the image.
The ablation tests in Section~\ref{sec:ablation} and Table~\ref{tab:ablation-results} show that the largest degradation occurs for the wide-field configuration that shuffles the input order, removes positional encoding, and uses cross-entropy loss alone.  Section~\ref{sec:ablation} also shows that the distortion augmentation during training does not improve per-position classification accuracy, while the model performs well across diverse test datasets incorporating real-world lens distortions.

The dependence of accuracy on brightness ordering suggests a sensitivity of the model to the photometric instrument. TESS per-position classification accuracy on real images is lower than the simulated validation accuracy (Section~\ref{sec:realdata-recognition} and \ref{sec:model-and-training}). Spatially varying photometric offsets between readout channels may alter brightness ranks in ways not captured by random magnitude perturbations \citep{10.1117/1.JATIS.1.1.014003}. Preliminary tests on mosaic images from the GOTTA prototype \citep{2021AnABC..93..628L,Wang2025} also showed limited performance. The contribution of photometric systematics to these differences requires further testing. The small effect of the lens vignetting tested in Section~\ref{sec:lens-vignetting} also indicates that the influence of photometric variation should be assessed for specific perturbation patterns.

Beyond professional observatories, the method could help amateur observers identify star fields in consumer-camera images or determine the pointing of a portable telescope mount before its pointing model is reliable. Smartphone-assisted observing systems such as Celestron's StarSense Explorer\footnote{\url{https://www.celestron.com/pages/starsense-explorer-technology}} illustrate a related use of image-based sky identification. The range of focal lengths and optical designs covered by our models is relevant to these applications.

Accurate WCS solutions, nevertheless, require downstream geometric validation and quality control of the predicted correspondences and resulting fits.
Future work should expand the number of usable input stars and reliable correspondences to support more flexible WCS models, strengthen geometric verification, and improve simulations of spatially varying photometric responses and detector structures. Simultaneously, instrument-specific model adaptation should also be investigated as a means of extending applicability to new observing systems.

\section*{Acknowledgements}
This work is supported by the National Key R\&D Program of China (subproject No. 2025YFF0511203 under project No. 2025YFF0511200), the National Natural Science Foundation of China (grant No. 12588202), the Strategic Priority Research Program of the Chinese Academy of Sciences (grant No. XDB1160302), research grants from the China Manned Space Project, the New Cornerstone Science Foundation through the New Cornerstone Investigator Program and the XPLORER PRIZE, and China Science and Technology Cloud (CSTCloud).

Generative AI declaration. The authors used OpenAI's GPT-5.6 sol and GPT-6.1 sol to help develop the WCS solver and test code and to polish the manuscript. The authors directed and reviewed this work and take full responsibility for the code and manuscript.

\section*{Conflict of Interest}
Authors declare no conflict of interest.

\section*{Data Availability}
The Python inference code and download instructions for the trained ONNX weights of both models are available at \url{https://github.com/quan787/zystarsolver_project}.
TESS full-frame images are publicly available from the Mikulski Archive for Space Telescopes at \url{https://archive.stsci.edu/missions-and-data/tess}.

\bibliographystyle{rasti}
\bibliography{references}

\bsp
\label{lastpage}
\end{document}